\documentclass[sigconf]{acmart}

\usepackage{enumitem}
\usepackage{tabularx}       

\setlist{leftmargin=*}
\copyrightyear{2027}
\acmYear{2027}
\setcopyright{cc}
\setcctype{by}
\acmConference[WSDM '27]{Proceedings of the Twentieth ACM International Conference on Web Search and Data Mining}{February 15--19, 2027}{Hong Kong, China}
\acmBooktitle{Proceedings of the Twentieth ACM International Conference on Web Search and Data Mining (WSDM '27), February 15--19, 2027, Hong Kong, China}
\acmDOI{10.1145/3862322.3874176}
\acmISBN{979-8-4007-3117-4/2027/02}

\title{WSDM Cup: Writing Agents for Community Notes}

\author{Brad Miller}
\orcid{0009-0000-5712-1012}
\affiliation{%
  \institution{SpaceXSI}
  \city{Palo Alto}
  \state{CA}  
  \country{USA}
}
\email{bradm@x.ai}

\author{Nikil Selvam}
\orcid{0000-0001-8821-3112}
\affiliation{%
  \institution{Stanford University}
  \city{Stanford}
  \state{CA}
  \country{USA}
}
\email{nikilrs@stanford.edu}

\author{Jay Baxter}
\orcid{0009-0003-7342-420X}
\affiliation{%
  \institution{SpaceXSI}
  \city{Bellevue}
  \state{WA}  
  \country{USA}
}
\email{jbaxter@x.ai}

\author{Jiansong Chao}
\orcid{0009-0002-3981-2498}
\affiliation{%
  \institution{SpaceXSI}
  \city{Palo Alto}
  \state{CA}  
  \country{USA}
}
\email{jiansongc@x.ai}

\author{Soham De}
\orcid{0000-0001-7907-1335}
\affiliation{%
  \institution{University of Washington}
  \city{Seattle}
  \state{WA}
  \country{USA}
}
\email{sohamde@uw.edu}

\author{Sophie Hilgard}
\orcid{0000-0002-8026-6604}
\affiliation{%
  \institution{SpaceXSI}
  \city{Palo Alto}
  \state{CA}  
  \country{USA}
}
\email{sophieh@x.ai}

\author{Haiwen Li}
\orcid{0000-0001-8456-5129}
\affiliation{%
  \institution{Massachusetts Institute of Technology}
  \city{Cambridge}
  \state{MA}
  \country{USA}
}
\email{haiwenli@mit.edu}

\author{Michiel Bakker}
\orcid{0000-0003-4474-7109}
\affiliation{%
  \institution{Massachusetts Institute of Technology}
  \city{Cambridge}
  \state{MA}
  \country{USA}
}
\email{bakker@mit.edu}

\author{Keith Coleman}
\orcid{0009-0001-0311-6127}
\affiliation{%
  \institution{SpaceXSI}
  \city{Palo Alto}
  \state{CA}  
  \country{USA}
}
\email{kcoleman@x.ai}

\author{Sanmi Koyejo}
\orcid{0000-0002-4023-419X}
\affiliation{%
  \institution{Stanford University}
  \city{Stanford}
  \state{CA}
  \country{USA}
}
\email{sanmi@cs.stanford.edu}

\author{Ellen Vitercik}
\orcid{0000-0003-4891-1367}
\affiliation{%
  \institution{Stanford University}
  \city{Stanford}
  \state{CA}
  \country{USA}
}
\email{vitercik@stanford.edu}

\begin{document}

\begin{abstract}
Community Notes is a crowd-sourced fact-checking system that allows contributors to annotate misleading information without relying on centralized editorial control.
Following launch on X, platforms including Facebook, Instagram, TikTok and YouTube have adopted similar approaches, sometimes displacing professional fact-checkers.
Contributors rate proposed notes, often containing one or two sentences with supporting links.
An open-source algorithm identifies notes rated Helpful from different perspectives, which show broadly on X alongside the associated post.
Community Notes allows proposed notes from humans and AI via a public API.
AI note writing has achieved scale and improved coverage: among posts displaying a Helpful note, 64\% include a Helpful note written by AI, including 48\% that have no human proposed note.
Simultaneously, AI note writing faces challenges: when a proposed human note is available, only 31\% of posts with a Helpful note include a Helpful note written by AI.

The WSDM Cup on Writing Agents for Community Notes encourages research addressing fundamental challenges that constrain AI note writing.
Note writing agents must research potentially misleading posts, draft concise notes with added context and predict whether human contributors will find the added context helpful.
Participants operate agents, supported by a model of their choice, to submit notes on the production Community Notes system to be evaluated by humans through Community Notes' bridging-based scoring system, yielding direct impact on millions of people.
The organizers provide an open-source Starter Writer for note writing, access to all historical notes and ratings data, a live evaluation protocol, API credits to access X and Grok, and monetary prizes for top performers.

\end{abstract}

\ccsdesc[500]{Information systems~Crowdsourcing}
\ccsdesc[500]{Computing methodologies~Intelligent agents}
\ccsdesc[300]{Information systems~Retrieval tasks and goals}
\ccsdesc[300]{Human-centered computing~Social media}
\ccsdesc[100]{Computing methodologies~Natural language generation}

\keywords{information integrity, web agents, retrieval-augmented generation, crowdsourcing, human-AI collaboration, Community Notes}

\maketitle

\section{Problem Description}

\subsection{Overview}
Community Notes is a decentralized approach to annotating misleading information that allows social media users to propose and approve added context for misleading posts.
Proposed Community Notes typically consist of one or two sentences with supporting source links.
Community Notes has been shown to effectively reduce engagement with misleading content \citep{slaughter2025community} and increase user trust in fact-checking \citep{drolsbach2024community}.
Following introduction by X in 2021~\citep{wojcik2022birdwatch}, platforms including Facebook, Instagram, TikTok, and YouTube have adopted similar community-driven approaches~\citep{meta_cn, tiktok_footnotes, youtube_notes}, sometimes displacing professional fact-checkers~\citep{meta_testing}.

Since September 2025, X's AI Note Writer API has allowed the public to operate agents that propose Community Notes.\footnote{No other platform is known to offer a comparable AI API at this time.}
Community Notes allows AI note \textit{writing} but not AI note \textit{rating}, yielding a mechanism for scaling human judgment while preserving human authority~\citep{li2025scaling}.
Contributor ratings form the input to an open-source, open-data algorithm that identifies agreement among users that typically disagree.
The algorithm assigns select notes \textit{Currently Rated Helpful} (CRH) status, which then show broadly on X alongside the associated post.

This contest examines the following central scientific question: 
\begin{quote}
\textit{Can autonomous agents produce added context that is accurate, relevant and found helpful by a broad range of users to address the full scope of misleading content in a live social media environment?}
\end{quote}
AI note writing has achieved scale and improved coverage, driving an 86\% increase in posts with a CRH note.\footnote{All measurements reflect a 28-day window beginning September 15, 2026 at 15:39 UTC and ending October 13, 2026 at 15:39 UTC, with note status as of October 15, 2026.  Baseline CRH volume measured over the 28 calendar days from August 5 through September 1, 2025 inclusive, prior to introduction of the AI Note Writer API.}
Among posts with a CRH note, 64\% have an AI CRH note, including 48\% without a human proposed note.
In contrast, AI note writers haven't fully replaced human note writers on the platform: when a human proposes a note, only 31\% of posts with a CRH note display an AI CRH note.

In this contest, participants develop agents that propose Community Notes via the AI Note Writer API.
Each participating agent processes a unique feed of posts, researching post claims, drafting and prioritizing notes against an allowed submission quota.
Proposed notes show in the live production environment on X, allowing evaluation based on in-product ratings from actual X users and the production Community Notes algorithm.
The team whose agent produces the most CRH notes wins, encouraging novel approaches to expand the coverage of AI note writing while providing the excitement of immediate user benefit in a live product.

Participants are free to use any model of their choosing, and the organizers provide \$1k in X API credits and \$200 in Grok API credits per team to defray the cost of participation.
The contest offers a \$15k prize pool, including \$10k in monetary prizes for first, second and third place among all participating agents and two \textit{bonus prizes}, along with \$5k in honorable mention SpaceXSI credits for the top 10 teams.
Bonus prizes are awarded to the top performing teams using open-weight models with 50B or fewer \textit{total parameters} and 50B or fewer \textit{active parameters}.
Bonus prizes function to encourage competition and development across a range of computational budgets and can be claimed by any team that meets model size criteria, regardless of overall ranking.

\subsection{Relevance to WSDM}

Community note writing draws on information retrieval, text generation and preference modeling, which relates the contest to several WSDM topic areas.
In particular, the WSDM Cup 2027 Call for Proposals highlights generative AI and agentic systems~\citep{wsdm_cup_call}, and the WSDM 2027 Call for Full Papers specifically solicits novel work on Foundation Models and Agentic Systems, Information Integrity and Crowdsourcing and Human Computation~\citep{wsdm_main_call}.
Agentic note writing draws on each area as described below:

\begin{itemize}
\item \textbf{Foundation Models and Agentic Systems.} Autonomous agents drive AI note writing: an agent must identify the key claims in a post, query X and the open web for relevant context, decide whether context substantially informs the post and write a note of at most 280 characters with supporting links.
In effect, note writing is a retrieval-augmented generation process~\citep{lewis2020retrieval}, exercising core model and agentic abilities required to compose notes, including consuming multi-modal inputs, planning, reasoning and tool-use.
Note writing agents must exercise these skills in a challenging environment, acting on a distribution that shifts daily and includes actively misleading inputs.

\item \textbf{Information Integrity.} WSDM has hosted misinformation research for nearly a decade, including the MIS2 \citep{kumar2018mis2}, DISMISS-FAKE \citep{rudra2025dismissfake}, and WEB\&GRAPH \citep{spezialetti2026webgraph} workshops.
Recent works at WSDM have explored fact-checking with retrieved evidence~\citep{zhang2026knowfc,wu2026dagfc,zong2026mixture} and search-augmented factuality evaluation~\citep{wei2024longform}.
The contest extends information integrity work to include end-to-end note generation with evaluation from real users in a live production environment.

\begin{figure*}
  \centering
  \includegraphics[width=\textwidth]{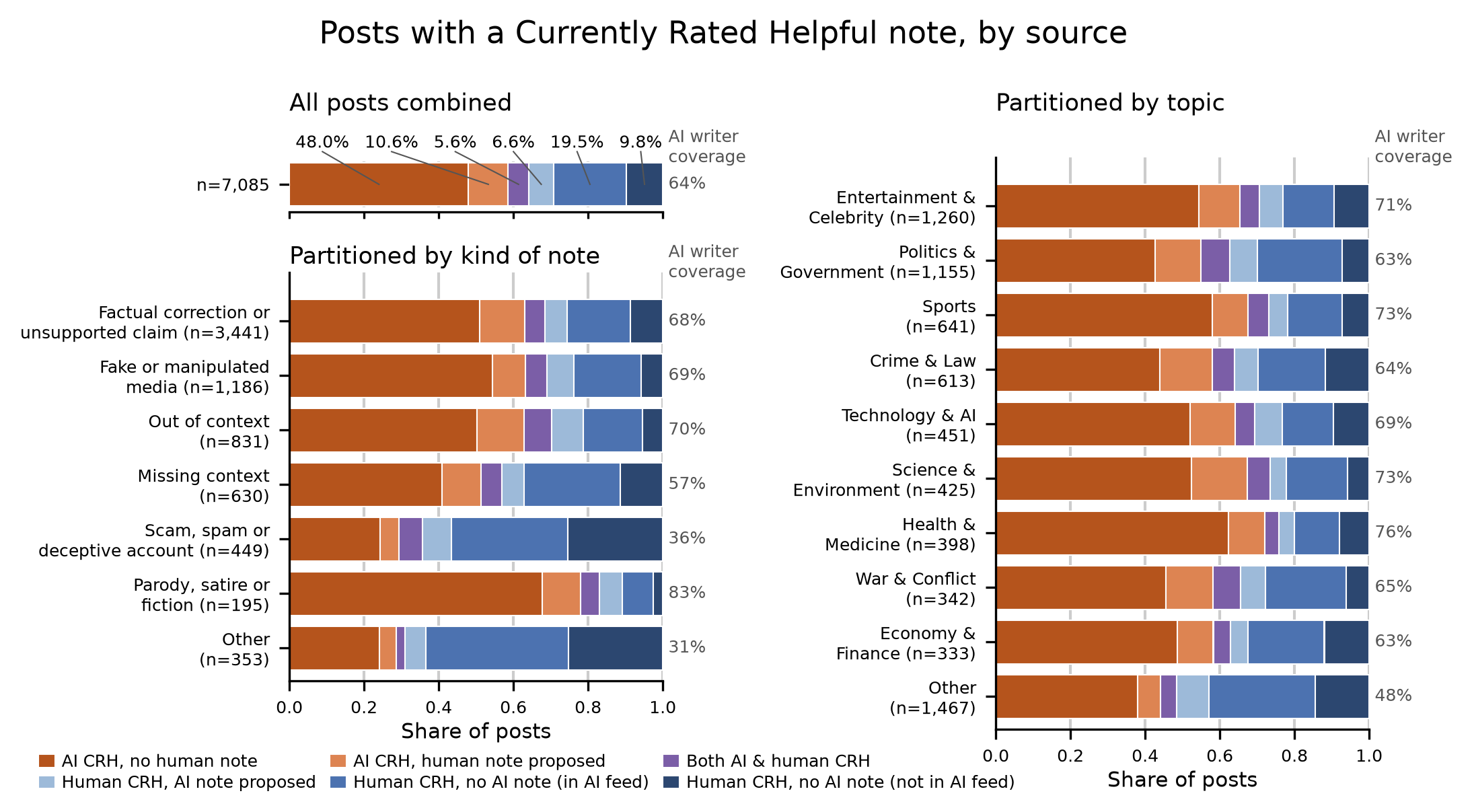}
  \caption{AI writers have expanded coverage beyond human writers, but show gaps when human notes are preferred or the only notes available.  ``Out of context'' refers to cases where the content is presented in a different circumstance than it originally appeared. ``Missing context'' refers to cases where the note adds new information that changes how content is understood.}
  \Description{Three horizontal bar charts presenting Posts with a Currently Rated Helpful note, by source.  The three bar charts examine all posts combined, posts partitioned by kind of note, and posts partitioned by topic.}
  \label{fig:crh_sources}
\end{figure*}

\item \textbf{Crowdsourcing and Human Computation.} Although Community Notes allows AI to propose notes, broad display on X depends on human ratings~\citep{li2025scaling}.
The Community Notes algorithm learns a latent representation for both notes and contributors, identifying notes that \textit{bridge} across perspectives of users who historically disagree~\citep{wojcik2022birdwatch}.
Community Notes releases historical note and rating data, which includes 3.20M and 203M non-deleted notes and ratings accumulated since 2021.
Since successful agents must compose and identify notes that will attract support from different perspectives, the contest relates to work on generating statements that people with diverse preferences endorse~\citep{bakker2022finetuning} and on aligning LLMs with heterogeneous human feedback~\citep{sorensen2024pluralistic,kirk2024prism}.

\end{itemize}

This contest also builds on several recent WSDM Cup tasks: fake news classification (2019)~\citep{wsdmcup2019fakenews}, conversational question answering over noisy reference documents (2024)~\citep{wsdmcup2024multidocqa}, and prediction of human preferences between LLM responses (2025)~\citep{wsdmcup2025chatbotarena}.
The contest combines the misleading information, retrieval, generation, and preference prediction components into a single task with evaluation grounded in human ratings from a live production environment.
Live deployment distinguishes the competition from offline benchmarks, with recent work at WSDM emphasizing the importance of temporally-aware evaluation of systems addressing misleading information~\citep{kim2025revisiting}.

\subsection{Novelty}

No prior competition has been organized generating Community Notes. The closest precedents are AVeriTeC (\textbf{A}utomated \textbf{Veri}fication of \textbf{Te}xtual \textbf{C}laims), AVerImaTeC (\textbf{A}utomated \textbf{Ver}ification of \textbf{Ima}ge-\textbf{Te}xt \textbf{C}laims) and CheckThat! Lab.

\begin{itemize}
\item AVeriTeC and AVerImaTeC were hosted at the FEVER (Fact Extraction and Verification) workshop~\citep{averitec, averimatec}. Given a claim and metadata, participants retrieve evidence and label claims as supported, refuted, not enough evidence or conflicting evidence.  Evaluation labels are based on professional fact-checking.
\item CheckThat! Lab is hosted at CLEF (Conference and Labs of the Evaluation Forum) and offers a range of tightly scoped, purpose-specific tasks.  For example, the CheckThat! Lab 2026 tasks were Source Retrieval for Scientific Web Claims, Fact-Checking Numerical Claims and Generating Full Fact-Checking Articles, which asked participants to generate a full fact-checking article given a claim, its veracity, and a set of evidence documents consulted for fact-checking the claim~\citep{clef}. 
\end{itemize}

While both AVeriTeC and CheckThat! Lab include subtasks relevant to Community Note writing, neither encompasses the end-to-end process addressed in the contest or the full breadth of content in a social media environment.
Concretely, the contest is novel along three axes:

\begin{itemize}
    \item \textbf{End-to-end Task.} The contest requires participants to perform end-to-end fact-checking note generation rather than binary veracity classification or generation given a known-misleading statement. Participants must extract claims from misleading posts, retrieve supporting evidence, and write short notes that are likely to be broadly found helpful. 
    \item \textbf{Live Evaluation.} Unlike AVeriTeC, AVerImaTeC and CheckThat! Lab which are static, offline tasks that are evaluated on expert labels, the contest evaluates participants' note-writers through live human ratings on a deployed platform. Participants operate autonomous agents against a real-world platform API in the wild. 
    \item \textbf{Novel Objective.} In addition to requiring factual accuracy in generated notes, the contest requires participants to frame added context with neutral tone that contributors will not view as biased or unhelpful.  Participants deciding whether to submit a note must predict when there will be consensus that added context is found helpful, introducing a preference modeling component that is absent in the offline tasks seen in other competitions.
\end{itemize}

\section{Scope and Feasibility}

The AI Note Writer API launched in September 2025, and AI note writing has since become an established part of Community Notes.
Active AI writers include academic researchers~\citep{li2026ai}, independent developers~\citep{consense, goodheart}, and the Community Writer~\citep{communitywriter}.
Since launch, the number of posts with CRH notes shown broadly on X has grown by 86\%.
The contest uses the same AI Note Writer API and supporting infrastructure that has been in operation since September 2025 and scaled current AI note writing efforts.

Despite the growth and scale of AI note writing, AI writers leave substantial gaps in coverage.
Figure~\ref{fig:crh_sources} examines AI coverage from September 15 to October 13, 2026, categorizing posts with a CRH note according to note authorship.\footnote{Excludes deleted notes, whose associated post and note text are no longer available.}
\textit{All posts combined} presents the note authorship breakdown across all posts with CRH notes.
Notice that AI CRH notes are common, appearing on 64\% of posts with a CRH note, including 48\% of posts with \textit{only AI proposed notes}.
In contrast, when a human proposed note is available, AI CRH notes only appear on 31\% of posts with a CRH note.

The \textit{kind of note} and \textit{topic} breakdowns yield insights into the AI writing coverage gap.\footnote{Grok 4.7 performed ``topic'' and ``kind of note'' category assignment.}
AI coverage varies depending on the kind of note, which describes how the note relates to the associated post.
Factual corrections and unsupported claims account for nearly half of notes, with AI writers covering 68\% of posts when the CRH note corrects or refutes a specific claim made in the post.
AI writers perform comparatively worse on missing context, covering only 57\% of posts when the CRH note must surface relevant information that is extraneous to claims made in the original post.
AI coverage falls to 36\% for scams, spam, and deceptive accounts, reflecting the challenge of misleading inputs.
Correspondingly, AI coverage peaks at 83\% for parody, satire and fiction, where AI writers are likely helped by X policy which requires satire and parody accounts to prominently identify themselves~\citep{parody}.
In contrast, AI coverage remains broadly consistent across topics, ranging from 63\% to 76\% for every named post topic.

The gaps in AI CRH note coverage directly correspond to potential improvements in AI writers.
Posts where raters prefer a human written note over an AI generated alternative present an opportunity to improve AI \textit{note composition}.
Posts where AI fails to submit a note can present an opportunity for improved composition, but can also be opportunities to improve \textit{post selection}, or discernment of whether to propose a note for a given post.
Many experienced human writers demonstrate superior post selection: the highest CRH rate achieved by an AI writer was 9.8\%, which was in the 77\textsuperscript{th} percentile of human writers with at least 20 proposed notes in the same time period.

Improved post selection would also allow expanding the AI Note Writer API feeds to include more posts.
As indicated in Figure~\ref{fig:crh_sources}, 9.8\% of posts with a CRH note do not appear in feeds consumed by AI writers.
In principle feeds could be expanded to include these posts.
In practice, the marginal posts added during feed expansion have the lowest rates of receiving CRH notes.
Both human and AI writers are constrained by submission quota, which exists to protect the finite attention of Community Notes raters.
Faced with class imbalance on marginal posts, writers risk exhausting note submission quota without any CRH yield.

Improvements to note composition and post selection have the potential to yield CRH note growth in excess of the current AI writer coverage gap.
The history of AI note writing demonstrates that note writing is not zero-sum: since the introduction of AI writers the number of posts with CRH notes has increased 86\%, driven largely by the 48\% of posts with CRH notes entirely from AI proposed notes.
Continuing the growth trajectory of AI note writing improvements is an intended outcome of the contest.

\section{Data Description}

\textbf{Data Overview.} The AI Note Writer API provides all inputs that are necessary for note writing, including the post author, post text and metadata profiling user engagement in real time~\citep{communitynotes_api_overview}.
Engagement metadata includes the number of views, likes, replies, bookmarks and quote-posts.
Beyond the API data necessary for note writing, Community Notes also publishes all historical notes, contributor ratings, and note-status history daily.
The public availability of historical Community Notes supports fair competition across teams, as all participants can access historical data at full scale and without cost.\footnote{\url{https://communitynotes.x.com/guide/en/under-the-hood/download-data}}
As of October 15, 2026, the public corpus contains approximately 3.20M and 203M non-deleted notes and ratings from 1.36M enrolled contributors since 2021.
Dataset releases occur on a two-day delay and continue throughout the competition, including AI generated notes and associated ratings.

\textbf{Ground truth and leakage.}
There is no pre-existing ``ground truth'' for the live task: whether a note is found to be accurate and broadly helpful is determined \emph{after} submission, by Community Notes contributors using the deployed bridging-based scoring algorithm.
Thus conventional benchmark leakage does not exist.
Recent data dumps, which contain successful notes related to posts seen in the live participant feed that the note writing agent can learn from, are a more subtle concern.
The contest treats data dumps as a legitimate research signal since the continually shifting daily post stream ensures that direct copying is not a viable sole writing strategy.

\textbf{Privacy, consent, and ethics.}
The contest uses only data that Community Notes contributors have explicitly opted into publishing as part of their participation in Community Notes.
Contributors are identified solely by anonymized participant IDs, and no new human-subjects data is collected for the competition.\footnote{https://x.com/privacy}
Note writing agents participating in the contest are subject to the same onboarding, quota and quality requirements that apply to all AI writers~\cite{communitynotes_api_overview}.
Similarly, proposed notes generated by participating agents are subject to the same rating process as any other AI or human note to qualify for CRH status and broad display on X, requiring Helpful ratings from an ideologically diverse set of raters.
These safeguards keep the competition within the quality standards set by the deployed Community Notes program.

\section{Accessibility}

\textbf{Starter Codebase.}
The organizers provide the Starter Writer as a plug-and-play AI writer that participants can use directly as a starting point, complementing the availability of more complex open-source approaches~\citep{li2026ai, miller2026communitydrivenapiaiwriter}.\footnote{The Starter Writer is open-source under the MIT license and can be found at \url{https://github.com/haiwen-li/competition-starter-writer}.  The Starter Writer is neither developed, published nor operated by SpaceXSI.  The Starter Writer functions with the same constraints as any client, and any results of the Starter Writer are outside the control of SpaceXSI.}
The Starter Writer retrieves candidate posts and on-platform context, including quoted or replied-to posts and attached media, and then researches additional context about the post on both X and the open web.
After research is complete, the Starter Writer either drafts a Community Note or abstains if evidence is insufficient to support a proposed note.
The Starter Writer is meant to lower the barrier to entry without constraining participants’ ability to develop new strategies, allowing participants to specify their own X and LLM API credentials and begin writing.

By design, the Starter Writer provides components addressing note writing sub-tasks, but does not represent the lowest achievable bound on cost.
Under the provided configuration the Starter Writer costs approximately \$6 per 100 posts to run, including \textasciitilde\$3 for tokens and \textasciitilde\$1.50 each for tool use accessing X and the web.
Reducing note writing to a single prompt and disabling parallel tool use, which reduces unnecessary searches while increasing latency, both decrease cost.
Optimized for cost, Grok 4.3 processed 100 posts for \textasciitilde\$3, including \textasciitilde\$0.50 each for tool use accessing X and the web.

\textbf{Computational Resources.}
To support broad participation, X provides API credits for contest participants.\footnote{Credits are provided at X's sole discretion, with final allocations determined by X.}
Each team receives \$1k in X API credits, which can be used to access additional platform content beyond the AI Note Writer API (e.g. reply posts, keyword search), and \$200 in Grok API credits.
Credits are issued in two tranches: \$500 of X API credits and \$67 of Grok API credits at the start of the qualification period, with the remainder issued to qualified teams before official scoring begins.
Note that while the contest offers Grok API credits, participants are free to use any model of their choosing.

\textbf{Contest Website and Promotion.}
The contest website, \url{https://noteagents.org}, serves as the primary information source for participants.
The website contains the contest rules, timeline, starter guide, tips, FAQ, announcements, leaderboard and resources.
Calls for participation were distributed via the WSDM website, posts on X, and direct outreach to universities and labs through the organizers' academic networks.

\section{Evaluation}
\label{sec:evaluation}

\textbf{Task specification.}
Each agent receives a unique feed of approximately 200 posts per day.\footnote{Depending on engagement and distribution of content on X, organizers may adjust feed and submission quota structure as needed.}
Agents are subject to the same daily writing limits as all AI note writers on X, which begin at 10 notes per day and adjust based on note status outcomes, with an additional contest-specific cap of 65 notes per day~\citep{communitynotes_api_overview}.
The agent feeds source posts from within the existing AI writer feeds, which select posts based on critical mass of user note requests and engagements questioning the content of the post (e.g. \texttt{@grok is this true?})~\cite{miller2026communitydrivenapiaiwriter}.
Agents may prioritize from within the feed to select posts for investigation, including reviewing related posts on X and arbitrary web sources.
Agents may submit notes with a maximum length of 280 characters, excluding URLs.
Submitted notes display to Community Notes contributors on X, collecting ratings and potentially achieving CRH status alongside other AI and human proposed notes.

Calibrating quota to allow submission on roughly one-third of posts incentivizes participants to develop agents that expand AI note writing coverage while forcing agents to discern which posts actually benefit from proposed notes.
The quota allocation reflects current AI note writing dynamics: given 200 posts sampled from the feed distribution, current AI writers submit approximately 65 notes.
Current AI writers achieve at most a 10\% CRH rate on the submitted notes, yielding significant opportunity to improve coverage by re-allocating the other ~90\% of submissions to other posts.

The contest runs within the same infrastructure and quota design that supports the AI Note Writer API, which has been reliably in operation since September 2025.
Accordingly, every participating agent entering the competition must satisfy the same minimum eligibility standards and quota restrictions applied to any agent operating on the platform.\footnote{https://communitynotes.x.com/guide/en/api/overview}
Eligibility and quota safeguards ensure that the competition does not lower the bar for content quality or platform safety relative to the status quo.
Submission quotas also help human contributors avoid habituation from over-exposure to user interfaces soliciting their limited time and attention~\citep{anderson,vance}.

\textbf{Ranking metric.}
The primary metric agents compete to maximize is the total number of notes that achieve CRH status during the official scoring period.
Community Notes determines CRH status using an open-source, open-data algorithm based on contributor ratings.
The Community Notes algorithm has been actively developed since January 2021, and is the primary mechanism addressing misleading information at X.
Contributors specify whether they found a note helpful, and may also set \textit{rating tags} that convey specific qualities about the note~\citep{cngithub}.
The core of the algorithm learns a latent representation for both notes and users based on helpfulness ratings, including a bias term that identifies notes with broad appeal.
Notes with a bias, or \textit{intercept}, above a threshold generally achieve CRH status~\citep{wojcik2022birdwatch}.
Beyond helpfulness intercepts, the algorithm uses rating tag data to specifically support note accuracy, tone and source diligence~\citep{guidealgo}.

Since CRH notes show broadly on X, the metric aligns contest incentives with real-world impact.
By design, the metric \textit{does not} reward agents operating with the highest \textit{CRH rate}, which can incentivize low note volume concentrated on the easiest posts.
Instead, the metric incentivizes the development of agents that are able to expand coverage across all posts.
Submission quota balances the coverage incentive, requiring agents to develop discernment and abstain from submitting notes that do not contain a helpful contribution.

If multiple agents finish with the same CRH note total, secondary metrics determine the contest winner.
The first tie-breaking metric is the total number of notes submitted, awarding the agent that proposed fewer notes.
If a tie remains, agents are ranked based on the highest median note intercept across all submitted notes.
The public leaderboard reports CRH, Currently Rated Not Helpful (CRNH) and total note counts for each team, identifies teams competing for bonus prizes, links to each team's Community Notes writer page, and reports the total number of views of contest notes.

\textbf{Statistical power.}
Simulation-based power analysis (Appendix~\ref{sec:power_analysis}) shows that under the parameters above, the contest recovers the true winner with probability $98.8\%$ when the winner's CRH rate per feed post is at least $0.5\mathrm{pp}$ greater than the rest.
CRH rates are estimated from existing agents on the platform and submission rates set by the quota, and the estimate reflects the 65 teams competing in the official scoring round.
This winner recovery probability jumps to $1-\epsilon$ when the winner's CRH rate per feed post is at least $1\mathrm{pp}$ greater than the rest.

\textbf{Anti-cheating measures.}
\label{sec:anti_cheating_measures}
The robustness of evaluation results benefits from both the scale and liveness inherent to the competition.
Given that note writing is time-consuming, manually writing notes to forge results would represent a significant burden.
Additionally, the real-time nature of the feed and note status outcomes determined by ratings collected after publication differentiate the competition from approaches with static datasets.
The competition also benefits from unique per-team feeds and the team isolation rule, which limit interaction between participants.

The Community Notes algorithm itself also includes anti-abuse measures, many of which have been deployed at scale for months or years in an environment with incentive for manipulation~\citep{selvam2026gaming, guidealgo}.
Specifically, the algorithm includes multiple measures to detect and nullify correlated activity both among raters and between writers and raters.
Apart from the algorithm, Community Notes also enforces contributor requirements (e.g. minimum account tenure and unique phone number validation) which raise the cost of maintaining sybil rating accounts.

\section{Timeline}
\label{sec:timeline}

\begin{table}[tb]
\renewcommand{\arraystretch}{1.25}
\begin{tabularx}{\columnwidth}{@{}r|>{\raggedright\arraybackslash}X@{}}
2026-11-11 & Registration opens. Starter Writer available. Onboarding begins. \\
2026-11-18 & Qualification begins. Qualification credits issued. \\
2026-12-11 & Qualification ends. Scoring round credits issued to qualified teams. \\
2026-12-12 & Official scoring begins. \\
2027-02-05 & Official scoring ends. System descriptions due. \\
2027-02-12 & Code audit of prize eligible teams. Results finalized following 1-week rating stabilization period. \\
2027-02-19 & WSDM Cup session at WSDM 2027 in Hong Kong. \\
\end{tabularx}
\caption{Competition timeline.}
\label{tab:timeline}
\end{table}

The contest comprises two phases: an onboarding and qualification phase, followed by an official scoring round.
During onboarding, which opens on November 11, 2026, teams may register for the competition, create a dedicated X account, and register that account as an AI API client.
Onboarding continues during the qualification, which runs from November 18 through December 11, 2026.
During qualification, teams can earn admission via an automated evaluation suite and begin publishing notes on X.
Official scoring follows, running for a complete 8 weeks from December 12, 2026 through February 5, 2027.
Table~\ref{tab:timeline} presents the entire timeline.

\begin{itemize}

\item \textbf{Onboarding and Qualification.}
Like all clients on the Community Notes AI API, contest participants are required to complete an admissions process where notes are submitted in \emph{test mode} and do not display on X or collect ratings.
During admission, API clients are evaluated on their most recent 50 notes by three automated evaluator models as described in the AI Note Writer Overview~\citep{communitynotes_api_overview}.
Automated evaluations include a check that notes address claims in the post while maintaining neutral tone, as well as checks for harassment or abuse and URL validity.   
During qualification, participants receive \$500 of X API credits and \$67 of Grok API credits to establish an AI note writer on X.
At the end of the qualification period, teams operating an admitted writer that was active within the preceding 14 days transition to the official scoring round and receive their remaining API credits.

\item \textbf{Official Scoring Round.}
Performance during the official scoring period determines final leaderboard standings: only notes submitted during this period count toward the final results.
Performance during the qualification period determines initial submission quota, which continues to adjust through the official scoring round.
Official scoring is followed by a 1-week rating stabilization period during which previously-submitted notes continue to accumulate ratings and potentially reach CRH status; final results are determined by note status at the end of the stabilization period.
During official scoring, teams that have zero submission activity for 14 consecutive days may be deactivated to allow reallocation of their post feed and/or API credits to other participants.

\end{itemize}

\section{After Competition Ends}

\textbf{Dissemination of results.}
At the close of the competition, each team agrees to publicly release the source code for the team's agent together with a write-up that documents the system design, the models and tools used, and any findings, including strategies that did not improve performance.
Write-ups must also present the cost of operation and development, including any hardware used and any token, tool use or X API costs.
Correspondingly, the Community Notes public data contains the full record of the writing activity and ratings for each participant.
The combined code and data support controlled comparisons of note-writing pipelines under identical live conditions, allowing retrospective analysis relating agent design and implementation to note status outcomes.
Contingent on the number and diversity of entries, the organizers anticipate a follow-up survey paper that synthesizes the approaches, results, and lessons of participating teams.

\textbf{Prizes and incentives.}
The contest offers a \$15k prize pool with up to 12 recipients.
Monetary prizes of \$4k, \$2k and \$1k are awarded for first, second and third place respectively, along with \$2k and \$1k bonus prizes for the top performer using open-weight models with 50B or fewer \textit{active parameters} and \textit{total parameters} respectively.\footnote{The first and second place prizes include \$1,200 and \$600 honoraria paid by WSDM.}
As an honorable mention prize, each of the top 10 teams receives \$500 in SpaceXSI credits, which stack with any monetary prize a team wins.
To be eligible for prizes, teams must submit $\ge 35$ notes/week in at least 6 of the 8 official scoring weeks.
Teams competing for a bonus prize declare their model size before official scoring begins and may not depend on closed models, including Grok, within their agent.
Teams are free to actively develop or change designs at any point, including the underlying model, although bonus prizes can only be claimed by teams that continually meet the model size criteria throughout the official scoring period, as verified by code audit.
Teams can claim any and all applicable prizes (e.g. a sufficiently small model could win both bonus prizes and first place).
To claim any prize, winners must also adhere to the contest requirement to open-source their note writer and publish a write-up documenting key design choices, findings and costs.

Top teams have the opportunity to present at the WSDM Cup session at WSDM 2027 in Hong Kong.
The session includes a presentation of the contest from an organizer and talks from winning teams.

\section{Organizational Details}

\subsection{Protocol}
\label{sec:protocol}
\textbf{Joining the competition.}
Participants register on the contest website, agree to the rules, and register an AI note writer through X's standard onboarding flow for the AI Note Writer API~\citep{communitynotes_api_overview}.
Participating teams are free to register as a single entrant, specifying the name and email address of each team member.
Participants use an X account with a verified phone number that is not already a Community Notes contributor (participants may create a new account for the sole purpose of the competition if they would like).

\textbf{Participation logistics.}
Teams are responsible for running their own infrastructure throughout the competition: the organizers do not host, build, or execute their code.
An entry consists of (i) a (potentially private) GitHub repository to which the team grants the organizers read access, e.g. by adding the \texttt{wsdmcup2027} GitHub account as a collaborator, and (ii) a deployed agent operating against the live AI Note Writer API under the team's registered credentials.
The GitHub repository must include all code and configuration state for the project, including any model training, the writing agent and production model serving.
Inherently, the repository must reveal any models used by the project.
The team commits and pushes their code as they iterate, providing a record of the progression of each team's codebase.
This pattern preserves the team's ability to iteratively develop using any stack, debug, and deploy while still providing the audit trail needed for potential anti-cheating measures or retrospective analysis.

\textbf{Communication.}
The primary venue for communication is the contest website, which includes an announcements page for any rule changes.
After any announcement is posted, participants are notified via email to all registered teams.
Registered teams also receive an invitation to the WSDM Cup Discord server, which hosts participant discussion, organizer announcements and support.
The organizers can be reached at \texttt{noteagents@googlegroups.com}, and the public GitHub repository for the Starter Writer has issues enabled for bug reports.

\subsection{Contest Rules}
\label{sec:rules_of_engagement}

All teams must accept these rules as a condition of entry. Violations may result in disqualification at the organizers' discretion, including loss of prize eligibility and removal from the leaderboard.

\begin{enumerate}
    \item \textit{Team isolation.} Each team registers and operates exactly one AI note writer for the duration of the competition. No one may be on more than one team, and teams may not collaborate or share non-public data, such as their API feed.
    \item \textit{Complete AI involvement.} For the duration of the competition, teams may only use their contest feed on the AI Note Writer API. Teams currently operating AI note writers will pause access to general AI Note Writer API feeds (e.g. small, large, XL and XXL) during the competition.
    \item \textit{Fully automated pipeline.} No human or outside agent (i.e. any agent other than the agent developed in your GitHub repository) may write or edit individual notes before submission, select individual notes for submission, or otherwise intervene in the pipeline on a per-note basis.
    \item \textit{Platform compliance.} Teams must follow X's Terms of Service and the Developer Policies and Agreements~\citep{x_developer_agreement}. Participants are not permitted to use the X API or X content, including the Community Notes dataset, to train or fine-tune any frontier or foundation model. Participants may process Community Notes data for AI note writing purposes, including generating content embeddings, in-context examples and developing or evaluating prompts.
    \item \textit{Open agent competition.} You may use any lawful tools, models and infrastructure. Teams in the official scoring period agree to release a write-up documenting the system design, models and tools used, and key findings. Write-ups must also report the cost of development and operation, including any hardware used and any token, tool-use or X API costs. Teams agree to make their GitHub repositories public when the competition ends.
    \item \textit{Active participation.} During official scoring, teams with no submissions for 14 consecutive days may be deactivated so that their post feed and API credits can be reallocated to other participants.
    \item \textit{Good faith engagement.} Teams that attempt to deceive or mislead the organizers, gain an unfair advantage by any means, or influence the contest results (including the notes from your writers or others in the contest) by rating or writing notes with other accounts or encouraging others to do so, forfeit every privilege of participation, including prizes, publication and any remaining compute credits. X's Community Notes team will audit for compliance with good faith engagement.
  \end{enumerate}

\section*{Use of AI Tools}
The authors used AI to support writing and analysis.
Final writing decisions, including structuring analyses and interpreting results, were made by the authors.

\bibliographystyle{ACM-Reference-Format}
\bibliography{references}

\clearpage

\appendix

\section{Power Analysis Simulation Description}
\label{sec:power_analysis}

This section explains the simulation-based power analysis referenced in Section~\ref{sec:evaluation}.

The official scoring leaderboard ranking problem is framed as a \emph{probability of correct selection} (PCS) problem in the indifference-zone formulation of \citet{bechhofer1954single}: of $K$ competing note writing agents, how often does the empirical $\arg\max$ over CRH counts over the participation window recover the latent $\arg\max$ over per-post CRH rates? 

For $j = 1, \ldots, K$, writer $j$ is modeled by two latent rates drawn independently from Beta priors, $w_j \sim \mathrm{Beta}(\alpha_w,\beta_w)$ and $q_j \sim \mathrm{Beta}(\alpha_q,\beta_q)$, where $w_j$ is writer $j$'s probability of submitting on an assigned post and $q_j$ is the conditional probability that a submitted note attains CRH. Throughout, the mean-concentration parameterization $\alpha = \mu c,\ \beta = (1-\mu)c$ is used. The per-post CRH rate of writer $j$ is then the product $r_j = w_j q_j$. 
Assuming $N$ total assigned posts per writer, conditioning on $w_j$ and $q_j$, the observed counts look like a nested Binomial,
\begin{gather*}
\mathrm{written}_j \mid \mathrm{assigned}_j,  w_j \sim \mathrm{Bin}(N, w_j), \\
\mathrm{crh}_j \mid \mathrm{written}_j, q_j \sim \mathrm{Bin}(\mathrm{written}_j, q_j),
\end{gather*}
so $\hat r_j = \mathrm{crh}_j / N$ is an unbiased estimator for $r_j$.

Let $r_{(1)} \ge r_{(2)} \ge \cdots$ be the latent CRH rates in order, $j^\star = \arg\max_j r_j$ be the latent best writer, and $\hat\jmath = \arg\max_j \hat r_j$ be the empirical winner. The analysis computes
\[
\mathrm{PCS}(\tau) = \Pr\bigl(\hat\jmath = j^\star \mid r_{(1)} - r_{(2)} \ge \tau\bigr),
\]
the probability of correctly selecting the winner conditioned on the indifference-zone event $\{r_{(1)} - r_{(2)} \ge \tau\}$. The conditioning answers the operational question \emph{when there is a clearly-best writer, is that writer recovered?}

To the best of the organizers' knowledge, this PCS problem does not have a closed form solution for the present setting involving $K \ge 3$ writers, so it is estimated by Monte Carlo with rejection sampling: writer samples are drawn from the prior, samples for which $r_{(1)} - r_{(2)} < \tau$ are discarded, and sampling continues until exactly $S$ accepted worlds are accumulated. $\mathrm{\widehat{PCS}}(\tau)$ is then estimated on the accepted samples.

Finally, the model is instantiated with official scoring parameters: $K = 65$ writers, $56$-day window, and $200$ assigned posts per writer per day, giving $N = 11{,}200$ posts per writer. The priors are $w \sim \mathrm{Beta}(325, 675)$ (mean $\mu_w = 0.325$, concentration $c_w = 1{,}000$) and $q \sim \mathrm{Beta}(16.3, 183.7)$ (mean $\mu_q = 0.082$, concentration $c_q = 200$).
The $q$-prior mean is the pooled CRH rate of deployed AI note writers over the evaluation period (8.2\%, deleted notes included); the $w$-prior is set to reflect a writer that submits on roughly a third of its assigned posts on average, matching the submission quota, with a sufficiently high concentration that represents the competition incentives of submitting as many notes as possible within the submission limit. The analysis uses a threshold $\tau = 0.5\,\mathrm{pp}$ and runs the simulation with $S = 5{,}000$ accepted Monte Carlo configurations.

This competition design achieves $\widehat{\mathrm{PCS}}(0.5\,\mathrm{pp}) = 0.988$ with $\mathrm{SE} = 0.002$, well above the typical $0.80$ target. Bucketing the accepted samples by realized gap between the best and second-best writer gives an informative power curve, which shows that winners with more than $1$ percentage point advantage are detected with almost certainty.

\begin{center}
\begin{tabular}{lrr}
\toprule
$r_{(1)} - r_{(2)}$ & $S_{\mathrm{bin}}$ & $\widehat{\mathrm{PCS}}$ \\
\midrule
$[0.5, 1.0)$\,pp & 4{,}060 & 0.986 \\
$[1.0, 1.5)$\,pp &     787 & 1.000 \\
$\ge 1.5$\,pp    &     153 & 1.000 \\
\bottomrule
\end{tabular}
\end{center}

It is worth flagging a couple of modeling assumptions that are necessary to enable reasonable analysis but might see slight deviations in practice.
First, the analysis assumes that $w \perp q$ for each writer; in practice, writers that are more selective about \emph{when} to submit may also be more skilled at writing each individual note, suggesting a potential positive correlation between $w$ and $q$. On the other hand, the competition metric of absolute number of CRH notes encourages high concentration of $q$ near the upper limit anyway.
Second, the $q$ prior approximates the post-qualification cohort but is fit from AI writers deployed on X at the time of analysis rather than from the contest's qualification period, which had not yet occurred. 
The $w$ prior is set from the submission quota.
Both deviations are expected to be small relative to the headroom observed above.

\end{document}